\documentclass[aps,prb,reprint,floatfix,superscriptaddress,amsmath,amssymb,longbibliography]{revtex4-2}
\usepackage{graphicx,bm,booktabs}
\usepackage[colorlinks=true,allcolors=blue]{hyperref}

\begin{document}
\title{Pairing sign-sensitive Nonreciprocal Josephson Transport from Relative-Phase Relaxation in Multiband Superconductors}
\author{Guo-Liang Guo}
\email{sjtu2459870@sjtu.edu.cn}
\affiliation{Tsung-Dao Lee Institute, Shanghai Jiao Tong University, Shanghai 200240, China}
\affiliation{Shanghai Research Center for Quantum Sciences, Shanghai 201315, China}

\author{Xin Liu}
\email{phyliuxin@sjtu.edu.cn}
\affiliation{Tsung-Dao Lee Institute, Shanghai Jiao Tong University, Shanghai 200240, China}
\affiliation{School of Physics and Wuhan National High Magnetic Field Center, Huazhong University of Science and Technology, Wuhan, Hubei 430074, China}
\affiliation{Hefei National Laboratory, Hefei 230088, China National Laboratory, Hefei 230088, China}
\affiliation{Shanghai Research Center for Quantum Sciences, Shanghai 201315, China}

\begin{abstract}
We study the supercurrent transport between a single-band and a two-band superconductor with band-dependent anomalous Josephson couplings. Relaxation of the internal relative phase generates a second Josephson harmonic from purely sinusoidal interface channels. Its interference with the leading harmonic produces a field free diode response controlled jointly by the relative anomalous phase offset and channel imbalance. For the sign-reversed $s_{\pm}$ locking, destructive interference suppresses the leading harmonic near equal channel strengths, allowing sizable nonreciprocity at small relative offsets. For the sign preserving $s_{++}$ locking, the corresponding cancellation shifts by $\pi$, leaving a much weaker response under the same small-offset constraints. Analytical calculation and quasistatic phase dynamics identify reciprocal conditions and map the diode efficiency. We also propose an equivalent implementation based on a SQUID-embedded-SQUID circuit under an external magnetic flux. Our results establish a pairing sign-sensitive mechanism and a controlled transport protocol for testing interband gap signs, demonstrating the SDE as a powerful diagnostic tool for multi-band superconductors and a tunable element for superconducting electronics.
\end{abstract}
\maketitle

{\it Introduction $-$} Understanding the structure of the superconducting order parameter is essential for identifying the pairing mechanism in unconventional superconductors \cite{Sigrist1991,Wang2011,Chubukov2012,Miao2012,Boehmer2022,Harvey2025,Shen2026,Yang2026}. Traditional quasiparticle probes, such as angle-resolved photoemission spectroscopy (ARPES) and scanning tunnelling microscopy/spectroscopy (STM/S), resolve the momentum and spatial dependence of the superconducting excitation gap \cite{Damascelli2003,Fischer2007}, but they are primarily sensitive to its magnitude. In multiband superconductors, the relative signs of the gaps carry crucial phase information about the pairing interaction that gap magnitudes alone cannot reveal, making sign determination a central challenge in the study of multiband superconductors \cite{Hirschfeld2011}. Josephson transport provides such access because the supercurrent depends on the phase difference across the junction, with the leading contribution taking the form $I(\phi)\propto\sin\phi$ \cite{Josephson1974}. Phase-sensitive experiments—including corner junctions, corner superconducting quantum interference devices (SQUIDs), and tri-junctions—have established predominantly $d$-wave pairing in the cuprates \cite{Wollman1993,Tsuei1994,VanHarlingen1995,Tsuei2000}. However, these geometries rely on engineered junction shapes and crystal orientations to probe different order-parameter lobes, which limits their ability to resolve phase structure across distinct bands in multiband systems.

More recently, the superconducting diode effect (SDE)—characterized by nonreciprocal critical currents of unequal magnitude in opposite directions—has attracted intense interest both for its fundamental transport physics and for potential cryoelectronic applications \cite{Jiang2022,Zhang2022,Nadeem2023,Kochan2023,Mei2025,Wang2025,Yu2026,Shin2026,Yerin2026}. In Josephson junctions, this phenomenon manifests as the Josephson diode effect (JDE) and typically accompanied by a nonsinusoidal current-phase relation (CPR) with sizable higher order Fourier harmonics \cite{Pal2022,Davydova2022,Pal2022,Steiner2023,Maiani2023,Steiner2023}. In unconventional superconductors, the pairing symmetry and interface transparency or selectivity determine the amplitudes and phases of the Josephson harmonics, allowing the JDE to encode pairing-symmetry information, as explored in $d$-wave based Josephson junctions \cite{Tummuru2022,Zhu2023,Zhao2023,Patel2024,Brosco2024,Volkov2024,Ghosh2024,Wang2025a}. Multiband superconductors introduce an additional internal relative-phase degree of freedom, whose fluctuations give rise to the Leggett mode \cite{Leggett1966,Cuozzo2024}. Competing interband and interfacial couplings can frustrate this relative phase and stabilize states with spontaneously broken time-reversal symmetry (TRS) \cite{Ng2009,Ng2009a,Berg2011,Hu2012,Lin2012,Yerin2024}. Tracking the self-consistent response of this internal phase thus offers a way to connect nonreciprocal Josephson transport to interband phase frustration and locking.

\begin{figure}[t]
 \includegraphics[width=\columnwidth]{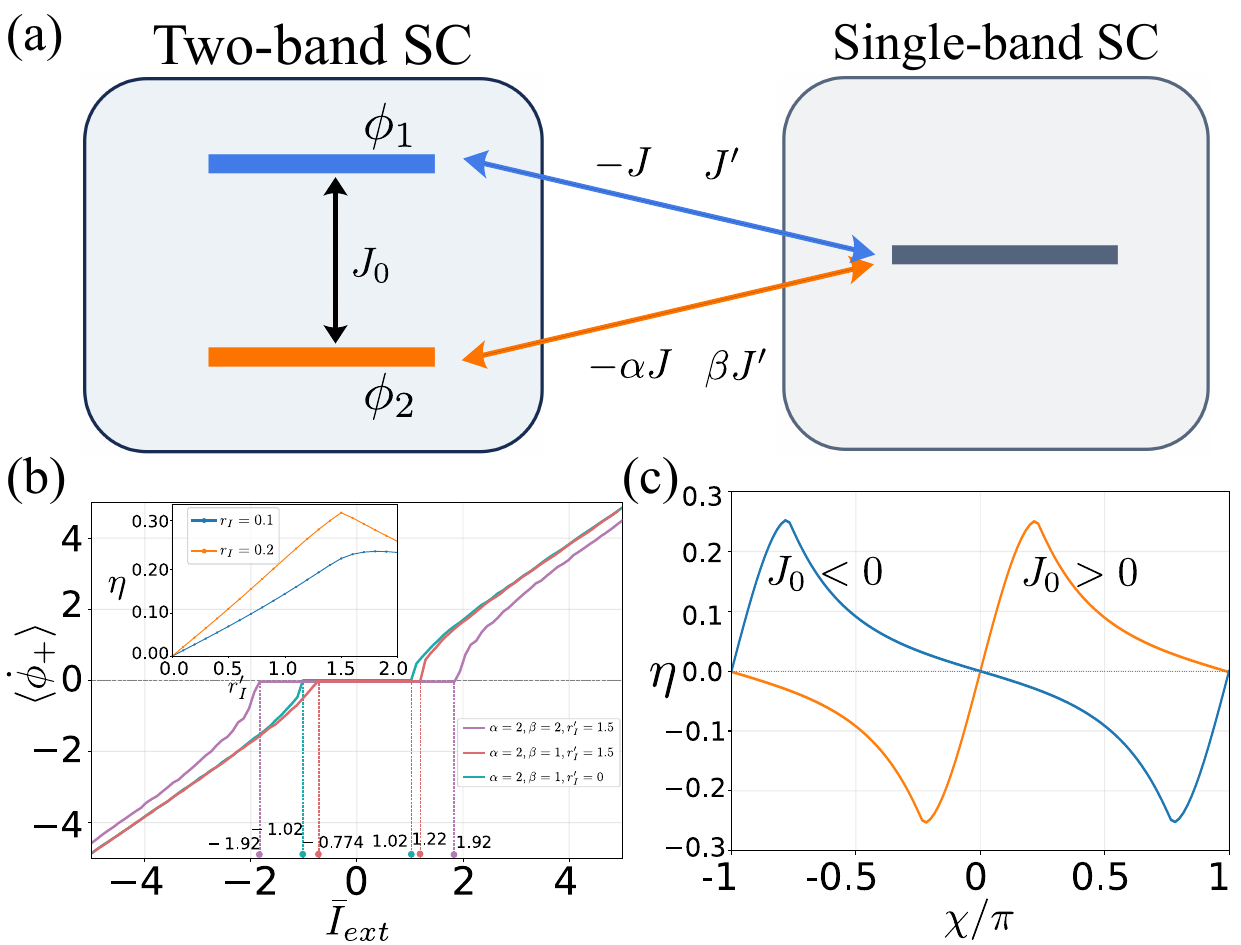}
 \caption{(a) Schematic of a Josephson junction between a single-band and a two-band superconductor, with interband coupling $J_0$ and interface couplings $-J$, $-\alpha J$, $J'$, and $\beta J'$. (b) Calculated current-voltage ($I$--$V$) characteristics with a diode effect (brick red curve) and without a diode effect (teal and mauve curves). Inset shows $\eta$ as a function of $r'_I$ for different values of $r_I$ at fixed $\alpha=2$ and $\beta=1$. (c) Diode efficiency $\eta$ versus relative phase offset $\chi$ for $J_0>0$ (orange curve) and $J_0<0$ (blue curve).}
 \label{device}
\end{figure}

In this work, we demonstrate how self-consistent relative-phase relaxation converts interband phase locking into a pairing sign-sensitive diode response in a Josephson junction between a conventional single-band superconductor and a two-band superconductor, as shown in Fig.~\ref{device}(a). For conventional $0$-junction channels without explicit time-reversal symmetry (TRS) breaking, the diode effect vanishes even the ground state breaks TRS. Introducing explicit TRS-breaking terms converts the channels into $\phi_0$ junctions. A sizable diode effect emerges when the two channels have comparable effective couplings and a relative phase offset away from $0$ and $\pi$, as shown in Fig.~\ref{device}(b). For comparable channel strengths, sign-reversed $s_{\pm}$ locking suppresses the leading harmonic near zero relative anomalous phase offset [the orange line in Fig.~\ref{device}(c)], whereas sign-preserving $s_{++}$ locking shifts the cancellation region by $\pi$ [the blue line in Fig.~\ref{device}(c)]. This produces a pronounced contrast in diode magnitude and polarity under the same small-offset constraints, offering a field-free route to tunable Josephson diode effects and a pairing sign-sensitive probe of interband gap signs in multiband superconductors.



We start from the Ginzburg-Landau(GL) description of the coupling of two-band superconductor Josephson-coupled to a single-band superconductor. Retaining the leading bilinear coupling terms, the free energy takes
\begin{equation}
    \begin{aligned}
    F=\sum_{i=1}^{3}F_0[\psi_i]+B(\psi_1^*\psi_2+\psi_2^*\psi_1)+\sum_{i=1,2}C_i(\psi_i^*\psi_3+\psi_3^*\psi_i),
    \end{aligned}
\end{equation}
where $\psi_{1,2}$ are the order parameters of the two-band superconductor, $\psi_3$ is that of the single-band
superconductor, and $F_0[\psi_i]$ is the free energy of each
uncoupled band. $|\psi_i|\sim\sqrt{1-T/T_{c,i}}$ near the critical temperature. The real coefficients $B$ and $C_i$ describe the interband coupling within the two-band superconductor
and the Josephson coupling of each band to the single-band
superconductor, respectively. With the phase difference of the two-band superconductor with respect to the single-band superconductor, $\psi_i\to|\psi_i|e^{i\phi_i}(i=1,2)$, the phase-dependent GL free energy becomes
\begin{equation}
    F(\phi_1,\phi_2)=F_0+J_0 \cos(\phi_1-\phi_2)-J\cos\phi_1-\alpha J\cos\phi_2,
    \label{Fe-mt}
\end{equation}
where $F_0$ collects the phase-independent contributions, $J_0\equiv2B|\psi_1||\psi_2|, J\equiv-2C_1|\psi_1||\psi_3|,\alpha J\equiv-2C_2|\psi_2||\psi_3|$. In the isolated two-band superconductor, the $J_0$ term favors $\phi_1-\phi_2=\pi$ for $J_0>0$ and $\phi_1-\phi_2=0$ for $J_0<0$, corresponding to $s_{\pm}$ and $s_{++}$ pairing, respectively. We here take $J>0$ and $\alpha>0$, so that each Josephson coupling to the single-band
superconductor favors a vanishing relative phase.

{\it Frustrated ground state in multi-band superconductor $-$}In a multi-band Josephson junction, it is convenient to introduce collective and relative phase coordinates in the presence of an external bias current $I_{\text{ext}}$,
\begin{equation}
 \phi_+=\frac{\phi_1+\phi_2}{2},\qquad
 \phi_-=\phi_1-\phi_2.
\end{equation}
The external current couples to the
collective phase, giving the effective washboard potential
\begin{equation}
    U=F(\phi_+,\phi_-)-\frac{\hbar}{2e}I_{ext}\phi_+.
    \label{Josephson-potential}
\end{equation}
which tilts the potential landscape along the $\phi_+$ direction. The critical current corresponds to the threshold at which a local minimum of $U$ disappears. Stationary states satisfy $\frac{\partial U}{\partial \phi_+}=\frac{\partial U}{\partial \phi_-}=0$. The first equation enforces total current conservation, whereas the second balances the two junction currents against the interband Josephson current. Since The system maintains TRS, potential~\eqref{Josephson-potential} are invariant under $(I_{ext},\phi_+,\phi_-)$ and $(-I_{ext},-\phi_+,-\phi_-)$. Consequently, the positive and negative critical currents defined by the existence of any locally stable state are equal in magnitude. Usually, the interband coupling is larger than the interface couplings, $|J_0|\gg J,\alpha J$, the relative phase is locked near $\pi$ for $J_0>0$ ($s_{\pm}$ pairing), leading to destructive interference between the two junction currents and a strongly suppressed critical current. Conversely, for $J_0<0$ ($s_{++}$ pairing), $\phi_-$ is locked near $0$ and the two junction currents interfere constructively \cite{supp}.

{\it JDE in multi-band Josephson junction$-$}
In superconductors, there may also exist explicit TRS breaking states, which can arise from the spontaneous orbital or spin magnetization in the normal state or superconducting pairing forms that violate TRS (i.e., $s+is$ pairing). The GL free energy may also include the term
\begin{equation}
\begin{aligned}
    F_m&=\sum_{j=1,2}iD_j(\psi_j^*\psi_3-\psi_j\psi_3^*)\\
    &=J'\sin(\phi_++\frac{\phi_-}{2})+\beta J'\sin(\phi_+-\frac{\phi_-}{2}).
\end{aligned}
    \label{Breaking-TRS}
\end{equation}
with $J'=2D_1|\psi_1||\psi_3|,\beta J'=2D_1|\psi_2||\psi_3|$ characterize the TRS breaking contributions to the two junction channels. The current-biased potential becomes 
\begin{equation}
    U_m=F(\phi_1,\phi_2)+F_m-\frac{\hbar}{2e}I_{ext}\phi_+.
    \label{full-U}
\end{equation}
This potential is generally not invariant
under
$(I_{\mathrm{ext}},\phi_+,\phi_-)
\mapsto(-I_{\mathrm{ext}},-\phi_+,-\phi_-)$,
allowing unequal magnitudes for the positive and negative critical currents.

\begin{figure}[t]
\includegraphics[width=\columnwidth]{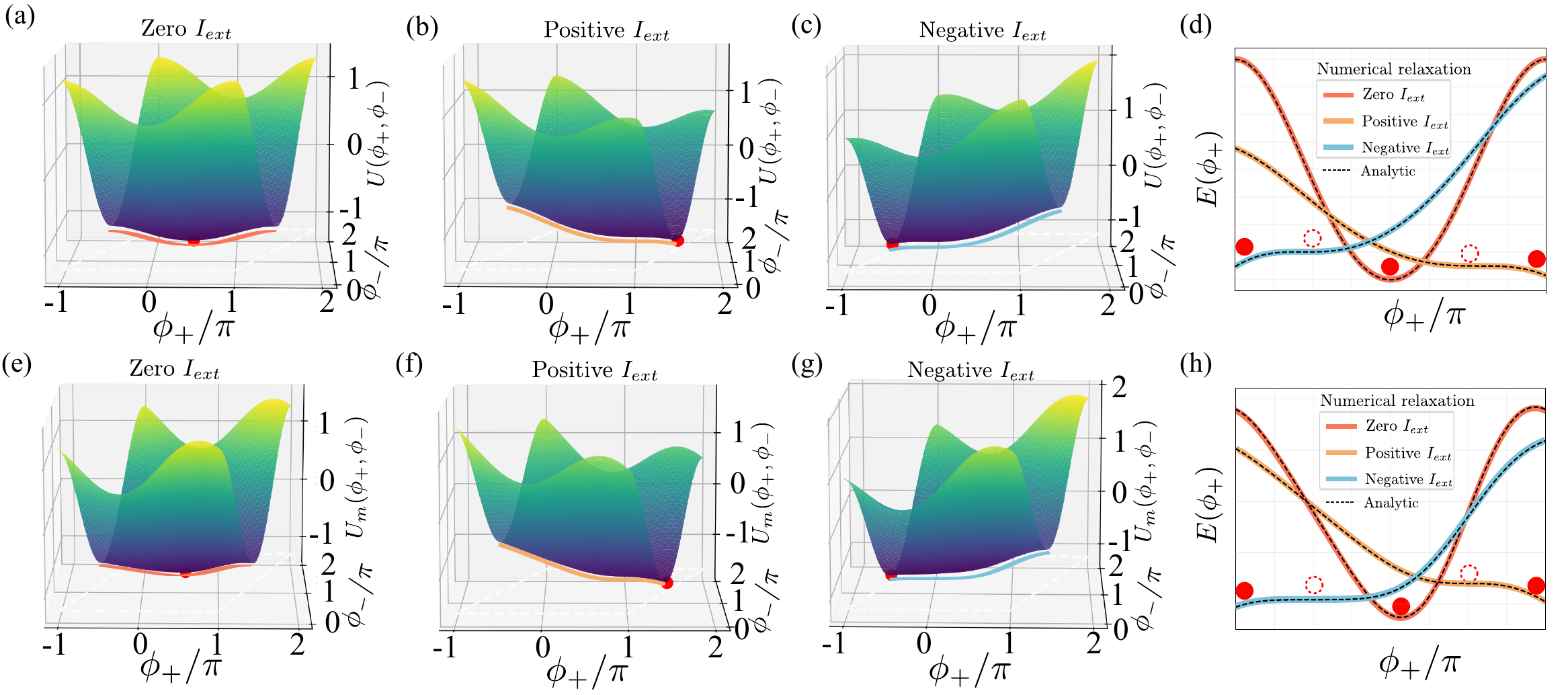} 
 \caption{(a)-(c) 2D potential landscapes of $U(\phi_+,\phi_-)$ at zero, positive, and negative bias currents, for $\alpha=2$, $\beta=1$, $r_I=0.1$, and $\bar{I}_{\mathrm{ext}}=0, 1.02, -1.02$. (d) Effective one-dimensional (1D) potential along $\phi_+$: colored curves are obtained from relaxing the 2D potential, indicated by the corresponding colored curves in (a)-(c), and black dashed curves show the analytical result from Eq.~\eqref{re-CPR}, $E(\phi_+)\propto\int_0^{\phi_+} I_{\mathrm{ext}}\,d\phi_+$. (e)-(h) Same as (a)-(d), but for $U_m(\phi_+,\phi_-)$ with an explicit time-reversal symmetry (TRS)-breaking term, for $\alpha=2$, $\beta=1$, $r_I=0.1$, $r'_I=1.5$, and $\bar{I}_{\mathrm{ext}}=0, 1.22, -0.774$. Red dots and open circles mark the fictitious phase particle.}
 \label{3D-potential}
\end{figure}

The origin of the nonreciprocal critical current can be understood from the potential landscapes in Fig.~\ref{3D-potential}. Consider first the TRS-preserving junction without $F_m$ [Figs.~\ref{3D-potential}(a)--(d)]. For strong interband coupling, $r_I=J/J_0\ll1$, the potential strongly confines the relative phase $\phi_-$, while allowing softer variations of the collective phase $\phi_+$. Thus, we fix $\phi_+$ and relax $\phi_-$ to the local energy minimum within the same valley. Repeating this procedure as $\phi_+$ varies traces the valley bottom and yields the one-dimensional energy profile along $\phi_+$ direction. The external current tilts the Josephson potential along the $\phi_+$ direction, and the critical current marks the threshold where the potential minimum disappears. At zero bias, the relaxed path is indicated by the vermilion curve in Fig.~\ref{3D-potential}(a). Opposite external currents tilt the landscape in opposite directions [Figs.~\ref{3D-potential}(b) and (c)], shifting the metastable minimum along the valley and reducing the corresponding escape barrier. The effective potentials are shown in Fig.~\ref{3D-potential}(d), where the colored solid curves obtained by numerical relaxation closely follow the black dashed analytic results. The zero-bias effective potential has mirror symmetry about its minimum, and thus $I_{c+}=|I_{c-}|$. The TRS-breaking contribution $F_m$ modifies potential landscape, shown in [Figs.~\ref{3D-potential}(e)--(h)]. The relaxed zero-bias profile in Fig.~\ref{3D-potential}(h) lacks mirror symmetry, rather than merely exhibiting a shift of its minimum. Consequently, the two bias directions probe inequivalent slopes, as illustrated by the tilted landscapes
in Figs.~\ref{3D-potential}(f) and (g)(h).

{\it Theoretical analysis of diode efficiency $-$}We next do a theoretical analysis to the diode effect. Normalizing the potential in Eq.~\eqref{full-U} by $J_0$ and combining the trigonometric terms yields
\begin{equation}
    \frac{U_m}{J_0}=\cos(\phi_1-\phi_2)-r_IR_1\cos(\phi_1+\delta_1)-r_IR_2\cos(\phi_2+\delta_2)-r_I\bar{I}_{ext}\phi_+.
\end{equation}
where $r_I=J/J_{0},r'_I=J'/J,\bar{I}_{ext}=I_{ext}/I_c$ and $I_c=\frac{2e}{\hbar}J$. This describes two coupled $\phi$-junctions under an external bias current, with $R_1=\sqrt{1+r_I^{'2}}, R_2=\sqrt{\alpha^2+\beta^2r_I^{'2}}$ the modified Josephson coupling strength, and channel phase offsets $\delta_1=\arctan r_I',\delta_2=\arctan (\beta r'_I/\alpha)$ with $\delta_{1(2)}\in[-\pi/2,\pi/2]$. Introducing $\theta_j=\phi_j+\delta_j$ and the relative offset $\chi=\delta_1-\delta_2$ we can rewrite the potential as
\begin{equation}
    \frac{U_m}{J_0}=\cos(\theta_1-\theta_2-\chi)-r_IR_1\cos\theta_1-r_IR_2\cos\theta_2-\frac{r_I \bar{I}_{ext}}{2}(\theta_1+\theta_2),
    \label{eq-U-theta}
\end{equation}
which parallels Eq.~\eqref{Josephson-potential} up to the relative offset $\chi$. For $\chi=0,\pi$ (corresponding to $r'_I=0$ or $\alpha=\beta$) the potential retain the TRS $U(\bar{I}_{ext},\theta_1,\theta_2)=U(-\bar{I}_{ext},-\theta_1,-\theta_2)$. An additional band-mirror symmetry exists when $R_1=R_2$, for which $U_m$ is invariant under $(\bar I_{\mathrm{ext}},\theta_1,\theta_2)
\mapsto(-\bar I_{\mathrm{ext}},-\theta_2,-\theta_1)$, irrespective of $\chi$. Either symmetry enforces $I_c^+=|I_c^-|$. Hence, $\chi\neq0,\pi$ and $R_1\neq R_2$ are necessary conditions for a diode response.

To obtain the effective 1D current-phase relation (CPR) of the junction and further the critical current, we introduce $\theta_+=(\theta_1+\theta_2)/2$ and $\theta_-=\theta_1-\theta_2$. The static solution of the potential satisfy the condition $\frac{\partial U_m}{\partial\theta_+}=\frac{\partial U_m}{\partial\theta_-}=0$. In the weak coupling limit $r_IR_1,r_IR_2\ll1$, minimizing with respect to $\theta_-$ pins $\theta_--\chi$ near $\pi$. So, in the first-order approximation, we can approximate the $\theta_-=\chi+\pi+\epsilon_{\pi}$ with $\epsilon_{\pi}\ll\pi$, and the effective 1D CPR can then be calculated as \cite{supp}
\begin{equation}
\begin{aligned}
    &\bar{I}_{ext,\pi}\approx r_I[R_1\cos(\theta_++\frac{\chi}{2})-R_2\cos(\theta_+-\frac{\chi}{2})]\\
    &+\frac{r_I^2}{8}[R_1^2\sin(2\theta_++\chi)+R_2^2\sin(2\theta_+-\chi)+2R_1R_2\sin2\theta_+].
    \label{re-CPR}
\end{aligned}
\end{equation}
The terms in the first square brackets constitute is the leading Josephson harmonic, with the relative minus sign reflecting the $\pi$ phase shift favored by $s_{\pm}$ interband coupling. The second harmonic arises from the self-consistent relaxation of the relative phase. Although both interface channels are sinusoidal in the original model, they exert a collective-phase-dependent torque on $\theta_-$. Eliminating the resulting displacement lowers the energy by the squared torque divided by twice the interband restoring curvature, generating the quadratic term in $I(\phi_+)$. The terms proportional to $R_1^2$ and $R_2^2$ describe feedback within each channel, while the $R_1R_2$ term describes coupling between the channels mediated by the relative-phase response. For sign-preserving pairing, we replace $\cos(\theta_1-\theta_2-\chi)\to-\cos(\theta_1-\theta_2-\chi)$ and approximate $\theta_-\approx\chi+\epsilon_0$, where $\epsilon_0$ the perturbation term. Under this approximation, the effective 1D CPR can also be calculated \cite{supp}.

\begin{figure}[t]
 \includegraphics[width=\columnwidth]{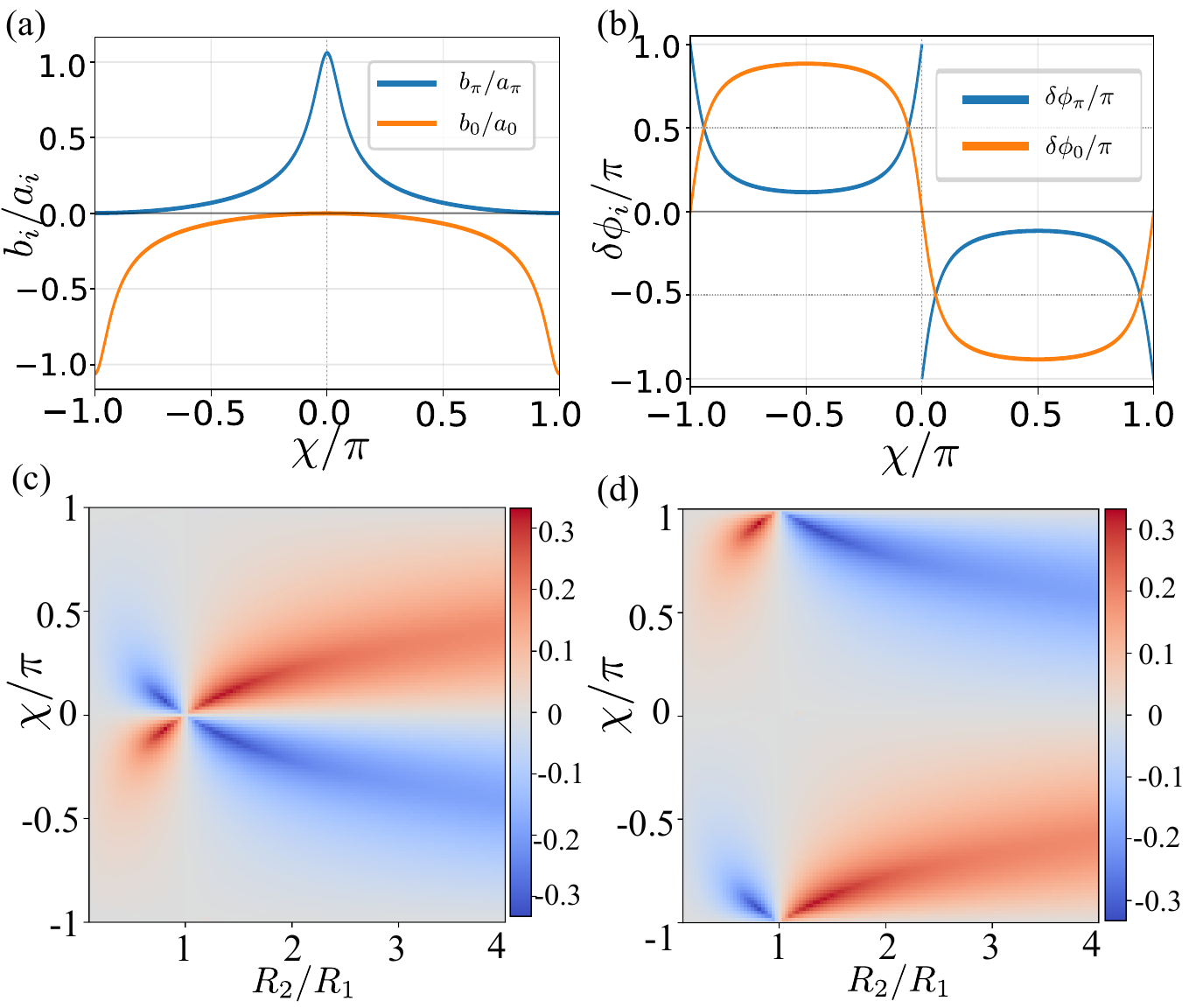}
 \caption{(a) and (b) The amplitude ratio $b_i/a_i$ and relative phase $\delta\phi_i$ ($i=0,\pi$) versus $\chi$, respectively, at fixed $R_2/R_1=1.2$. (c) and (d) Phase diagrams of $\eta$ in the $(\chi, R_2/R_1)$ plane for $r_I=0.1, R_1=3.5$ and $r_I=-0.1, R_1=3.5$, respectively, corresponding to sign-reversed and sign-preserving pairings.}
 \label{eta-phase-diagram}
\end{figure}

Because the diode effect relies on both higher harmonics and their relative phase \cite{Pal2022}, we can rewrite the effective 1D CPR as
\begin{equation}
    \bar{I}_{ext,i}=a_{i}\sin\varphi+b_i\sin(2\varphi+\delta\phi_i),
\end{equation}
where $i=0,\pi$ labels the sign-preserving and sign-reversed pairings, $a_i,b_i$ and $\delta\phi_i$ the amplitude and phase difference of the first and second harmonics \cite{supp}. The diode efficiency $\eta$ is maximized when $\vert{}b_i/a_i\vert{}=1/2$ and $\vert{}\delta\phi_i\vert{}=\pi/2$ \cite{Pal2022,Volkov2024}. Fig.~\ref{eta-phase-diagram}(a) and (b) show the amplitude ratio $b_i/a_i$ and phase difference $\delta\phi_i$ as a function of the relative phase offset $\chi$. Across the two pairing channels, $b_i/a_i$ takes opposite signs for $i=0$ and $i=\pi$, whereas $\delta\phi_i$ shares the same sign as $\chi$. Furthermore, $\vert{}b_i/a_i\vert{}$ approaches $0.5$ near $\chi\approx 0$ for $i=\pi$ and near $\chi\approx\pi$ for $i=0$. Consequently, large $\eta$ is expected near $\chi\approx 0$ for the corresponding channel, with a reversed diode polarity near $\chi\approx\pi$ as the pairing channel switches. 

With the expression, the diode efficiency $\eta$ can be theoretically obtained as
\begin{equation}
 \eta=
 -\frac{r_I(R_1^2-R_2^2)R_1R_2\sin\chi}
 {2(R_1^2+R_2^2-2R_1R_2\cos\chi)^{3/2}}
 +O(r^2).
 \label{ana-eta}
\end{equation}
This expression explicitly shows that $\eta$ vanishes when $\chi=0,\pi$ or $R_1=R_2$, and reverses sign under $\chi\mapsto-\chi$ or upon exchanging $R_1$ and $R_2$. In the small TRS contribution limit $\vert{}r'_I\vert{}\ll 1$ and $\vert{}\beta r'_I/\alpha\vert{}\ll 1$, we have $\eta\propto\chi\approx r'_I(1-\frac{\beta}{\alpha})$, which is linear to the TRS breaking contributions $r'_I$.

{\it Numerical calculation with dynamic evolution method $-$} As the external current tilts the Josephson potential along $\phi_+$ direction, we thus determine the critical currents by tracking the current-driven phase dynamics: Increasing the external current adiabatically and evolving the phase variables within the potential well until a nonzero time-averaged phase velocity develops. The Equation of motion (EOM) of the phase particle follows from the Euler-Lagrange (E-L)
\begin{equation}
    \frac{d}{dt}\left(\frac{\partial L}{\partial\dot{q}}\right)-\frac{\partial L}{\partial q}=-\frac{\partial D}{\partial\dot{q}},
    \label{EL-equation}
\end{equation}
where $L$ the Lagrange, $(q,\dot{q})$ the corresponding generalized coordinates and velocity, and here $q$ can be $\phi_+$ or $\phi_-$, $D$ is the Rayleigh dissipation term. Introducing the the dimensionless variable $t_0=\hbar/(2eRI_c), \tau=t/t_0,r_c=C_{int}/C,r_R=R/R_{int},\bar{I}_{ext}=I_{ext}/I_c$ and Stewart-McCumber parameter $\beta_c=2eR^2CI_c/\hbar$, where $C$ the geometric capacitance between the two superconductors, $C_{int}$ is an equivalent capacitance between the two band in multi-band superconductors, arising from Fermi-energy shifts during interband Cooper-pair transfer \cite{Leggett1966}, $R$ the resistance between the two superconductors, $R_{int}$ arising from the electron scattering between the two band in two-band superconductors \cite{Leggett1966}, the EOM becomes
\begin{equation}
\begin{aligned}
    & \beta_c\partial_{\tau\tau}\phi_+ + \partial_\tau\phi_+ + R_1\sin\left(\phi_+ + \frac{\phi_-}{2} + \delta_1\right)\\
    & \qquad + R_2\sin\left(\phi_+ - \frac{\phi_-}{2} + \delta_2\right) = \bar{I}_{ext} \\[1.5ex] 
    & \beta_cr_cr_I\partial_{\tau\tau}\phi_- + r_Rr_I\partial_\tau\phi_- - \sin\phi_-\\
    & + \frac{1}{2}r_IR_1\sin\left(\phi_+ + \frac{\phi_-}{2} + \delta_1\right) - \frac{1}{2} r_IR_2\sin\left(\phi_+ - \frac{\phi_-}{2} + \delta_2\right) = 0
    \label{eq-EOM}
\end{aligned}
\end{equation}
The first equation expresses Kirchhoff’s Current Law for the collective phase $\phi_+$, whereas the second equation governs the relative phase $\phi_-$, called the Leggett equation \cite{Leggett1966}. These equations applies to both $r_I>0$ and $r_I<0$, describing phase dynamics in a tilted potential with an inertial mass scale proportional to $\beta_c$ and relaxation scales of order $\beta_c$ and $\beta_c r_c/r_R$ for the $\phi_+$ and $\phi_-$ modes. Because junction capacitance affects running-state dynamics, retrapping, and switching under finite sweep rates without altering the static critical currents \cite{supp}, we set $\beta_c\to 0$ for simplicity. To extract the critical current, we first give the initial condition $\phi_+(0)=\phi_{+0},\phi_-(0)=\phi_{-0}$ and $\partial_{\tau}\phi_+=\partial_{\tau}\phi_-=0$, then increment $\bar{I}_{\mathrm{ext}}$ in small steps $\delta\bar{I}_{\mathrm{ext}}$, solving Eq.~\eqref{eq-EOM} to obtain stationary states and feeding each final state as the initial state for the next step, and repeating this process. The two current directions are examined in separate sweeps with the zero-bias preparation held fixed. We can finally get the $\bar{I}_{ext}=d\phi_+/d\tau$ curve. Retaining the static branch whenever it exists enforces adiabaticity, and the critical current corresponds to the threshold where a nonzero average phase velocity emerges. Figure~\ref{device}(c) shows the mean phase velocity as a function of the applied current. The zero-velocity plateau identifies the phase-locked regime, whose boundaries give the positive and negative critical currents. These thresholds are symmetric for $r'_I=0$ (teal curve) and for $\alpha=\beta$ (mauve curve), whereas setting both $r'_I\neq 0$ and $\alpha\neq\beta$ (brick-red curve) produces an asymmetric locked interval, and the inset shows $\eta$ as a function of the time-reversal symmetry (TRS)-breaking coupling: $\eta$ grows nearly linearly with $r'_I$ at small couplings and becomes nonmonotonic at larger $r'_I$. Using the relative offset $\chi$ and coupling strengths $R_1,R_2$, Fig.~\ref{eta-phase-diagram}(c) maps $\eta$ in the $(\chi, R_2/R_1)$ plane for $r_I=0.1$, matching the analytic prediction from Eq.~\eqref{re-CPR} \cite{supp}. The diode effect vanishes on the reciprocal lines $\chi=0,\pi$ and $R_1=R_2$. The largest magnitudes occur in lobes close to, but displaced from, $\chi=0$ and $R_2/R_1=1$. Here, destructive interference suppresses the leading harmonic so that the residual first harmonic becomes comparable to the relaxation-induced second harmonic, creating a pronounced asymmetry between the positive and negative extrema of the CPR. For $r_I=-0.1$, corresponding to $s_{++}$ pairing, the efficiency map shifts as shown in
Fig.~\ref{eta-phase-diagram}(d). The interband-preferred relative phase is now zero rather than $\pi$. The first Josephson harmonic cancellation region therefore moves to $\chi=\pm\pi$ and $R_2/R_1=1$. Accordingly, the high-efficiency lobes reverse the sign and shift from the vicinity of $\chi=0$ in Fig.~\ref{eta-phase-diagram}(c) to the upper and lower boundaries of Fig.~\ref{eta-phase-diagram}(d), consistent with the theoretical calculations in Fig.~\ref{eta-phase-diagram}(a) and (b). However, $\chi\to\pi$ requires $\delta_{1(2)}\to\pm\pi/2$, which means $\beta<0,r'_I\to\infty$.


\begin{figure}[t]
 \includegraphics[width=\columnwidth]{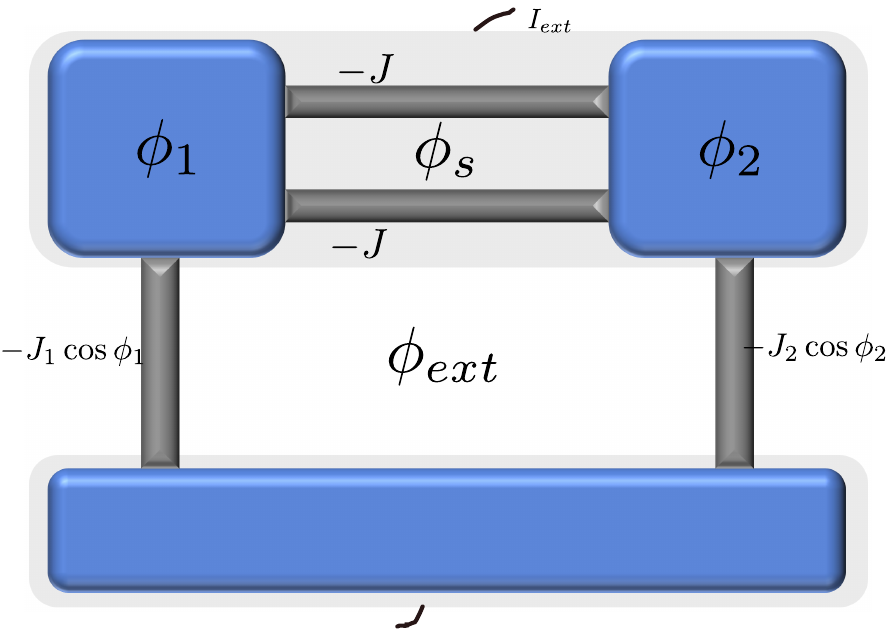}
 \caption{ Schematic of the SES circuit geometry under external magnetic fluxes $\phi_s$ and $\phi_{\mathrm{ext}}$. Blue and dark-gray regions denote the superconductors and tunnel barriers, respectively, light gray denotes the substrate, and the bias current flows between the two outer terminals (substrates).}
 \label{fig_ses}
\end{figure}

{\it Discussion and conclusion $-$} 
A broader numerical scan of Eq.~\eqref{eq-U-theta} yields diode efficiencies up to roughly $70\%$ over a wider parameter range \cite{supp}. However, such large efficiencies arise when the interband coupling and effective interface couplings become comparable, lying beyond the weak-coupling expansion above. We propose a concrete circuit implementation based on a SQUID-embedded-SQUID (SES) geometry under an external magnetic flux  (Fig.~\ref{fig_ses}). Two superconducting phases, $\phi_1$ and $\phi_2$, are coupled through a SQUID loop threaded by flux $\phi_s$, giving an effective coupling $-J\cos(\pi\phi_s/\phi_0)$ where $-J$ is the single-branch coupling strength and $\phi_0$ is the flux quantum. Coupling this loop to a third superconductor in a SQUID-like configuration with branch couplings $-J_1\cos\phi_1$ and $-J_2\cos\phi_2$ and an external flux phase offset $\phi_{\mathrm{ext}}$ yields the potential
\begin{equation}
U_{\mathrm{SES}} = -J\cos(\frac{\pi\phi_s}{\phi_0})\cos(\phi_1-\phi_2+\phi_{\mathrm{ext}}) - J_1\cos\phi_1 - J_2\cos\phi_2.
\end{equation}
This maps directly onto Eq.~\eqref{eq-U-theta} with $\phi_{\mathrm{ext}}$ playing the role of $\chi$. Varying $\phi_s$ tunes both the magnitude and sign of $-J\cos(\pi\phi_s/\phi_0)$, mimicking sign-reversed or sign-preserving interband couplings, while gate-tunable Josephson elements, as in gatemon qubits \cite{Larsen2015,Casparis2018}, allow independent control of $J$, $J_1$, and $J_2$.

In natural multiband platforms, candidate materials include $\mathrm{MgB}_2$ \cite{Nagamatsu2001}, iron-based superconductors \cite{Ding2008}, $\mathrm{NbSe}_2$ \cite{Xi2016,Zhang2022a}, and nickelates \cite{Li2019,Sun2023}. Explicit time-reversal symmetry breaking can arise from applying a magnetic field to a superconductor with strong spin-orbit coupling, or from coexisting superconductivity and magnetism, such as in $\mathrm{FeTeSe}$. Furthermore, scanning Josephson tunneling microscopy (SJTM) \cite{Wei2026,Li2026} can vary the effective channel asymmetry across the sample by scanning the tip position, offering a local probe to test the predicted pairing-sign-sensitive response. Besides, the emergence of higher-order Josephson harmonics is also beneficial for implementing the parity-protected superconducting qubits \cite{Kalashnikov2020,Smith2020}.

In summary, we have analyzed the Josephson diode effect in multiband superconductors, showing how internal relative-phase relaxation generates higher current-phase harmonics. The diode response is jointly governed by the relative anomalous phase shift $\chi$, channel imbalance, and harmonic competition. For $s_{\pm}$ locking, near-cancellation of the leading tunneling terms enhances relative nonreciprocity at small $\chi$, enabling a sizable diode efficiency even for a small relative phase offset. Under the same weak-coupling and small-$\chi$ conditions, $s_{++}$ locking instead yields constructive first-harmonic tunneling and a much weaker response, providing a pairing-sensitive signature within a well-constrained parameter regime.

\begin{acknowledgments}
We acknowledge useful discussions with Noah F. Q. Yuan. GL. Guo acknowledges the support of the National Natural Science Foundation of China (NSFC) (Grant No. 12604737). X. Liu acknowledges the support of the Innovation Program for Quantum Science and Technology (Grant No. 2021ZD0302700), the National Natural Science Foundation of China (NSFC) (Grant No. 12074133), the Shanghai Science and Technology Innovation Action Plan (Grant  No. 24LZ1400800) and the Project supported by Cultivation Project of Shanghai Research Center for Quantum Sciences (Grant No. LZPY2024).
\end{acknowledgments}

\bibliographystyle{apsrev4-2}
%

\end{document}